\documentclass[journal=apchd5, manuscript=article]{achemso}
\setkeys{acs}{keywords = true}

\usepackage[T1]{fontenc}

\usepackage{geometry}
\usepackage{physics}
\usepackage{subscript}
\usepackage{setspace}
\usepackage{graphicx}
\usepackage{float}
\newfloat{scheme}{htbp}{los}
\floatname{scheme}{Scheme}
\floatname{chart}{Chart}
\newfloat{graph}{htbp}{loh}

\usepackage{chemformula} 
\usepackage[version = 4]{mhchem} 

\title{Enhanced ultrafast interactions of single molecule and femtosecond lasers in endohedral-fullerenes probed with high harmonic generation
}

\author{Km Akanksha Dubey}
\email{akankshadubey256@gmail.com}

\author{Ofer Neufeld}
\email{ofern@technion.ac.il}
\affiliation{Technion- Israel Institute of Technology, Schulich Faculty of Chemistry and Helen Diller Quantum Center, Haifa, 3200003, Israel}

\usepackage{pdfpages}

\begin{document}

\begin{abstract}
  Fullerenes are well known to exhibit strong plasmonic resonances that enhance interactions between light and matter. In particular, caged encapsulated atoms/small molecules in fullerenes are isolated from the environment, and can simultaneously exhibit enhanced optical control due to larger light-matter coupling. However, the impact of such effects in the strong-field regime on femtosecond electron dynamics and highly nonlinear optics remains under-explored. We report extensive \textit{ab-initio} high harmonic generation (HHG) calculations from confined C$_{60}$-encaged molecules (testing H$_2$O, N$_2$, CaF, and SrF). By comparing to molecule-only and C$_{60}$-only simulations, we find that molecules within the cage can lead to HHG spectral fingerprints. In particular, some harmonic orders (both low-order and high-order) show strong interference effects that are telltale signs of the encaged set-up and orbital hybridization. Orientation-dependence of HHG spectra similarly exhibits signatures of the molecule's presence within the cage, arising as angular shifts in HHG yields. Dynamical electron-electron interactions are found to strongly affect these signatures. Lastly, we analyze the orbital-resolved laser-molecule interaction and uncover that molecule-associated orbitals can ionize almost an order of magnitude more efficiently within the fullerene. This is direct indication of the enhanced light-matter coupling inside the cage, which could have relevance for emerging quantum technologies. Conversely, C$_{60}$-associated orbitals can also interact much more strongly with the laser, which can enhance or suppress ionization rates of specific bands. Overall, our work forms a basis for applying nano-cage geometries for enhanced light-matter interactions in strong laser fields and for tuning ultrafast electron dynamics.

\end{abstract}

\section*{Keywords}
HHG, Ultrafast spectroscopy, TDDFT, ATI, fullerenes
\section{Introduction}
High harmonic generation (HHG) is a nonlinear process occurring when a material target emits photons at integer multiples of the fundamental frequency of the driving laser field irradiating it \cite{Ferenc1,Anne_Nature_reviews2022}. HHG is highly useful as a table-top source of coherent XUV\cite{kang_xuv_acsphotonics2025,KeV2}, as well as for ultrafast spectroscopic techniques and coherent laser control of matter \cite{katsuki_coherent_control_acs2018,amit_coherent_control2022,nirit_2025,nisoli_2022,OferPRX10_2019,Gaarde11_2022,Ofer13_sciadv.2023,Worner14_PhysRevX.2018,Ofer15_PRL.2019,Heide2022a,Neufeld2023a,Chen2026_ofer}. 
In the gas phase, HHG can be well described via a semi-classical recollision model for the electron dynamics; comprising of three consecutive steps of tunnel ionization driven by the intense laser, free acceleration in the laser driving field, and subsequent recombination \cite{Corkum18_PRL.1993}. This model has been extended to the quantum mechanical case \cite{Lewenstein19_PRA1994}, as well as to molecules that possess intricate geometrical structure and many-electron contributions to HHG \cite{Itatani_tomography_MO_nature2004, Corkum_nature2009, multi-orb_HHG_prl2015,science_n2_2008,coccia_jpcl_2026,Ofer12_PRR2020,Ofer13_sciadv.2023,Ofer2024_jpcl,Dubey&Neufeld_arxiv1_2026,tikhomirov_correlation_hhg_prl2017}. Indeed, the quantum mechanical electron trajectory picture in molecular HHG (i.e. multiple path interference \cite{Zair_Mol_quantum_path_inter_ChemPhys2013,nirit_mol_quantum_path_Faraday_Dis2016,coccia_jpcl_2026,ciappina_multislit_c60_pra2007}) describes many separate channels including ionization/recombination on various atomic sites in the molecule, initiating at different moments in time along the laser cycle, and exhibiting various initial velocities. In large systems this picture is quite complex, and the strong-field approximation and non-interacting electrons approximation can break down, requiring more accurate many-body treatments. For instance, in giant molecules and finite systems 
it has been shown that electron-electron interactions cannot be neglected\cite{wozniak_c60_hhg_2024_jpca,wozniak_noble_gas_clusters_PRA2024,Dubey&Neufeld_arxiv1_2026,madsen_corre_finite_systems_hhg_pra2022,c18_solid-like_hhg_SciAdv_2023}.

In all typical cases discussed above, the laser-molecule interaction has a fixed cross-section given by the laser and molecule parameters. For emerging quantum technologies, however, increasing the associated coupling between light and matter is desired. For example, increased coupling can be achieved in optical cavities, providing pathways to manipulate and control physical and chemical processes of interest \cite{Rubio_cavity_engineering_2025,narang_acs_photonics2024,exp_single_mol_emission_cavity_acsphotonics_2018,rubio_mol_cavities_pnas_2017,weichman_jcp_2026,science_cavity_induced_enhancement_2022,Hubener_cavity_NatMate_2021,schafer_mol_cavity_2018_acsphotonics,Tal_mol_cavity_transport_2025,umberto_pnas_2021,hanan_hBN_cavity_nanolett_2024,koppens_polaritons_2017,hagenmuller_polaritons_acsphotonics_2019,keren_cavity_superconductivity_nature2026}. However, achieving such coupling in gas-phase is highly challenging \cite{rubio_mol_cavities_pnas_2017,weichman_jcp_2026,weichman_jacs_2023}. Alternatively, strong light-matter coupling can also be realized in nanophotonic/plasmonic environments, e.g. due to local field enhancement\cite{nanophotonics_sub-wavelgth_prr_2025, dino_c60_nanocavity_prb2022,light-nanophotonics_nature2022,cox_plasmon_hhg_graphene_natcomm2017}.
In this realm Fullerenes are of growing interest due to their sub-nanometer structure that generates a giant ultrabroad plasmonic resonance driven dominantly by electronic correlations.  \cite{C60_plasmon_modes_jpcl_2021,subhadeep_c60_plasmon_sciadv_2025,eels_c60_plasmons_epjd_2012}. 
C\textsubscript{60} as a modulator of nanocavity plasmonic emissions \cite{c60_plasmonics_Au111_oe2012} and plasmon fullerene cavities have been experimentally realized and theoretically studied in recent decades \cite{c60_luminescence_oe2009,plasmon_fullerene_cavity_oe2018,dino_c60_nanocavity_prb2022}.
Fullerene-encaged entities- A@C\textsubscript{60} (A denoting an atom or molecule inside the cage), endohedral fullerenes, are engineered quantum systems that have also been synthesized \cite{synthesis_h2o-c60_science2011,whitby_synthesis_a-c60_2022}. These species can realize novel pathways in technological applications such as single photon sources, quantum technologies, molecular diodes, H\textsubscript{2}O@C\textsubscript{60} single molecule transistors, and single-molecule devices \cite{single_photon_source_c60_nanolett_2025,endofullerene_spin_natcomm_2020,subhadeep_c60_plasmon_sciadv_2025,endo_molecular_diodes_jacs_2019, single_mol_devices_acsmaterialslett_2022,endohedral_qubit_jacs_2026,H2O-C60_single_mol_transistor_nanolett_2021}.
However, light-matter coupling in endohedral systems remains largely unexplored in the ultrafast strong-field regime. Experiments on Ho\textsubscript{3}N@C\textsubscript{80} showed that its strong-field ionization differs from that of empty C\textsubscript{60}, which was attributed to encapsulation-induced symmetry breaking\cite{xiong_ho3n-c80_scirep_2017}. In HHG, to our knowledge only two theoretical works have considered endohedral fullerenes, both encaging single atoms. These predicted enhanced HHG yields either around the plasmonic resonance\cite{ganeev_endohedral_hhg_pra2011}, or due to increased recombination matrix elements\cite{topcu_h-c60_pra_2019}. Yet, whether the nano-cage enhances the strong-field coupling to the encaged molecule itself, and how the molecule in turn alters the response of the cage, has not been established. In particular, it is unknown if such effects arise across different species, whether they appear in both ionization and HHG, and if they extend spectrally beyond the plasmonic resonance. It's also unclear how to probe them. 

Here we address these questions with \textit{ab-initio} simulations of HHG and orbital-resolved ionization in fullerene-encaged molecules, systematically compared to both the free molecules and bare C\textsubscript{60}. Considering fullerene-encaged water (which has been recently realized as single molecule transistors \cite{H2O-C60_single_mol_transistor_nanolett_2021} and a platform for nuclear-spin isomer conversion\cite{h2o-c60_exp_ortho-para_prb2025}), we predict spectral fingerprints in HHG spectra attributed to the hybridized states of fullerene-encaged water, including an few eV cutoff energy extension, local structural interference minima in plateau harmonics, a factor of two increment in HHG yields of select harmonics, and altered orientation sensitivity in HHG yields.
We show that multi-orbital and electron-electron interactions play crucial roles in formation of these features, with indications of a plasmonic contribution. Most importantly, by studying the total ionization cross-section of molecule-specific orbitals inside/outside of the fullerene cage, we show that interaction cross sections inside the cage can increase by an order of magnitude, directly showing enhanced light-molecule coupling. We find that the encagement also causes enhanced light-matter coupling compared to bare C\textsubscript{60}, and a significant redistribution of ionization cross-sections across orbitals. We establish the generality of these effects by studying a number of relevant encaged molecular species, including H\textsubscript{2}O@C\textsubscript{60}, N\textsubscript{2}@C\textsubscript{60}, CaF@C\textsubscript{60}, and SrF@C\textsubscript{60}. Overall, our results establish enhanced coupling of light to single nano-encaged molecules in the strong-field and ultrafast laser regime and how this coupling manifests in spectra, which could open new pathways for coherent control and quantum technology. 

\begin{figure}[H]
  \centering
  \includegraphics[width=0.8\linewidth]{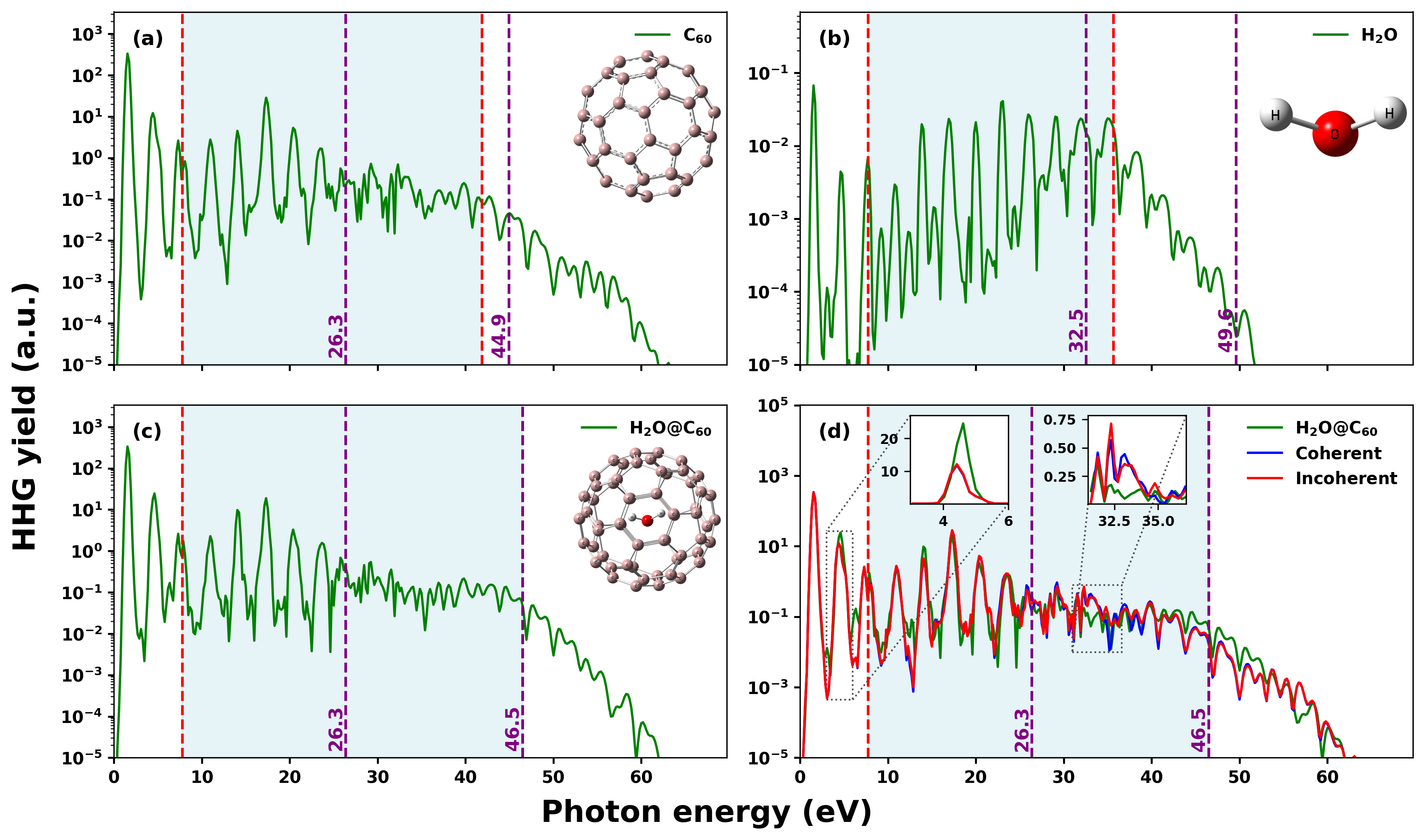}
  \caption{(a-d): Harmonic generation from C\textsubscript{60}, H\textsubscript{2}O, and H\textsubscript{2}O@C\textsubscript{60} including coherent/incoherent sum of harmonic emissions adding to endohedral emission (see text). The shaded light blue area marked by vertical red lines shows the plateau region of the spectrum for each target. Dashed purple vertical lines present the harmonic cutoffs corresponding to outermost and innermost molecular orbitals respectively. The insets in panel (d) show zoomed in view of lower harmonic energies and strong interference in the upper plateau region.}
  \label{fgr:fig.1}
\end{figure}

\section{Theoretical Methodology}
We next proceed to discuss our theoretical methodology. We employ time dependent density functional theory (TDDFT) in full 3D for simulating the real-time evolution of our selected systems under intense laser fields \cite{Ullrich2025}. Local density approximation (LDA) is employed for the exchange-correlation functional in adiabatic approximation, while we add a suitable self-interaction correction (SIC) to obtain proper ionization energies\cite{SIC_2002}. The light-driven electron dynamics are evolved in the time-dependent Kohn-Sham equations, which (in atomic units and length gauge) are:
\begin{equation}
i \partial_t \ket{\phi^{KS}_i(\mathbf{r},t)} =
- \frac{1}{2} \nabla^2 \ket{\phi^{KS}_i(\mathbf{r},t)} 
+ \left[
V_{KS}(\mathbf{r},t)
- \mathbf{E}(t)\cdot\mathbf{r}
\right]\ket{\phi^{KS}_i(\mathbf{r},t)}.
\label{1}
\end{equation}
The KS potential $V_{KS}(\mathbf{r},t)$ can be decomposed as: 
\begin{equation}
V_{KS}(\mathbf{r},t)=V_{ion}+\int d^3r' \frac{\rho(\mathbf{r'},t)}{|\mathbf{r}-\mathbf{r'}|}+V_{XC}[\rho(\mathbf{r},t)]. \label{2}
\end{equation}
Here $\ket{\phi^{KS}_i(\mathbf{r},t)}$ is the $i^{th}$ KS orbital. Electron interaction with the nuclei and core electrons is denoted by $V_{ion}$, and the second term in eq.\ref{2} denotes the Hartree potential. $\rho(\mathbf{r},t)$ is the time-dependent electron density, and the XC potential is denoted by $V_{XC}[\rho(\mathbf{r},t)]$.
$\mathbf{E}(t)$ in equation \eqref{1} is the time-dependent electric field of the driving laser. Within the dipole approximation, it has the form:  $\mathbf{E}(t) = E_{0} f(t) cos(\omega t) \hat{e}$, where $E_{0}$ is the field amplitude, $f(t)$ is the envelope function having a $sin^2$ form, $\omega$ is the carrier frequency, and $\hat{e}$ is a normalized unit vector that represents the laser polarization. Unless stated otherwise, the driving laser field is chosen as an 800 nm 8-cycle long pulse with a peak intensity of 10\textsuperscript{14} W/cm\textsuperscript{2} (the strong-field regime). The induced non-linear polarization is evaluated from the time-dependent electron density: $\mathbf{P}(t) = \int d^3r\mathbf{r}\rho(\mathbf{r},t)$, where $\rho(\textbf{r},t)$ is computed from the time-dependent KS orbitals. The dipole acceleration is calculated by taking the second time derivative of $\mathbf{P}(t)$. HHG spectra are evaluated from the squared modulus of Fourier transformed dipole acceleration with a temporal filter. Ionization rates are evaluated by projecting $\ket{\phi^{KS}_i(\mathbf{r},t)}$ onto the ground state (GS) orbitals $\ket{\phi^{KS}_i(\mathbf{r},t=0)}$.

All the DFT and TDDFT calculations are performed using Octopus code on real-space grids (including all relevant continuum states)\cite{octopus2020}. We consider a spherical simulation box of radius 50 a.u. and a Cartesian grid with a uniform spacing of 0.3 a.u. The GS KS equations are solved self-consistently with a SCF threshold of $10^{-8}$ Hartree. The geometries of the fullerene-encaged water, fullerene C\textsubscript{60}, and free water are optimized using the Gaussian program using its default optimization criteria \cite{g16_ref}. Optimized geometries were further tested via vibrational analysis confirming no imaginary frequencies found for any of our selected systems. Ions are frozen under fixed-nuclei the approximation, which should be a valid assumption for femtosecond timescale dynamics. The frozen core approximation was implemented with norm-conserving pseudopotentials replacing deep core states\cite{norm-cons_pseudo_1998}.
The time-step for propagation of the KS equations was taken converged at 4.8 as. In order to suppress spurious reflections of the accelerating electron wavepackets from the simulation box boundaries, we implemented a complex absorption potential (CAP) with suitable parameters (see SI).
All numerical parameters were tightly converged (see the SI).

\begin{figure}[H]
  \centering
  \includegraphics[width=1.0\linewidth]{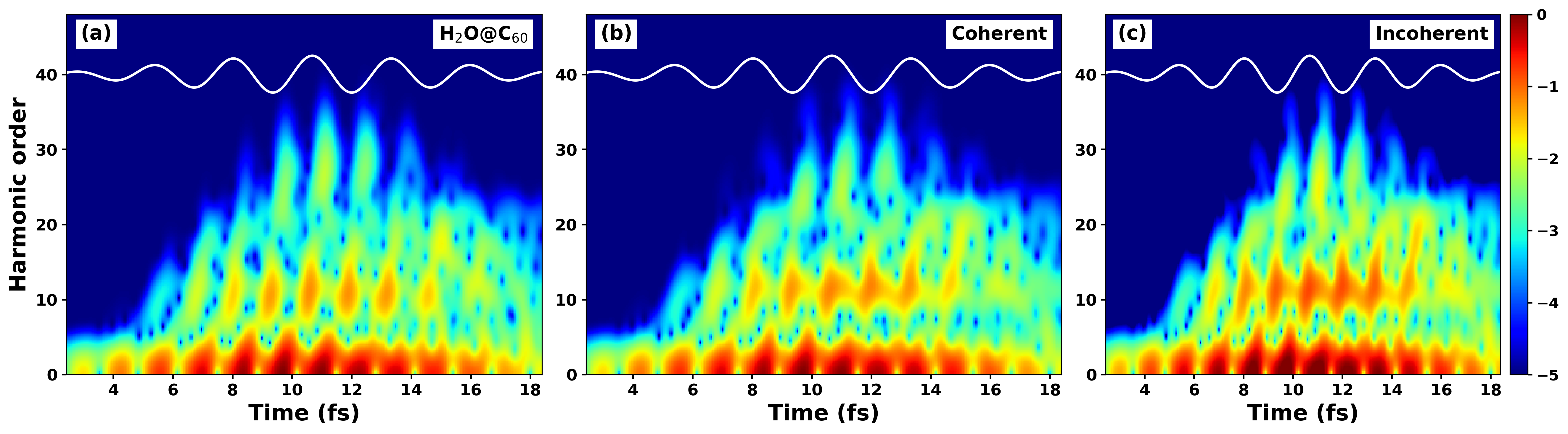}
  \caption{(a). Time-frequency analysis of harmonic generation from the endohedral water. (b). Gabor spectrogram evaluated from the sum of dipole acceleration components of C\textsubscript{60} and H\textsubscript{2}O. (c). Direct sum of Gabor spectrograms of C\textsubscript{60} and H\textsubscript{2}O.}
  \label{fgr:fig.2}
\end{figure}

\section{Results and Discussion}

\subsection{High harmonic generation}
We start our discussion with harmonic emission profiles of fullerene-encaged water, C\textsubscript{60}, and a free water molecule, all calculated with the methodology described above. Fig.\ref{fgr:fig.1}(c) presents HHG from the endohedral system, which exhibits a wide plateau that covers 7.5 eV - 46.5 eV (marked by vertical red lines). There are clear signatures of quantum interferences starting from $\sim$25 eV, which also appear in the bare C\textsubscript{60}. Purple lines indicate the semiclassical harmonic cutoff evaluated at ionization energies (I\textsubscript{p}) of the HOMO and the innermost orbital, respectively. Thus, overall the HHG cutoff matches quite well with semi-classical predictions, which also implies that deep orbitals also take part in the dynamics, explaining the origin of strong interferences. Contrarily, HHG from isolated water has very different cutoff and lacks such interference phenomena, as expected. Fig.\ref{fgr:fig.1}(d) compares the HHG emission from the endohedral system to its individual bare components, either summing the bare components responses coherently or incoherently. Overall, there is strong agreement between the spectra, which is excepted since C\textsubscript{60} has 30 times more occupied electrons compared to a single water molecule, meaning it dominates the nonlinear optical response. Still, some features in the full spectra cannot be reproduced by a coherent or incoherent sums of the bare responses. In particular, some lower order harmonics exhibit almost factor two enhanced HHG yields (HO 3 and 9). Moreover, a clear and sharp spectral minimum is evident at  $\sim$32.5 eV in the endohedral system, which suggests that the encaged molecule modifies the HHG response beyond a simple additive contribution (its origin is further analyzed below). We also note a small enhancement of the cutoff energy by few eV despite the HOMO I$_p$ hardly changing.

\begin{figure}[H]
  \centering
  \includegraphics[width=0.8\linewidth]{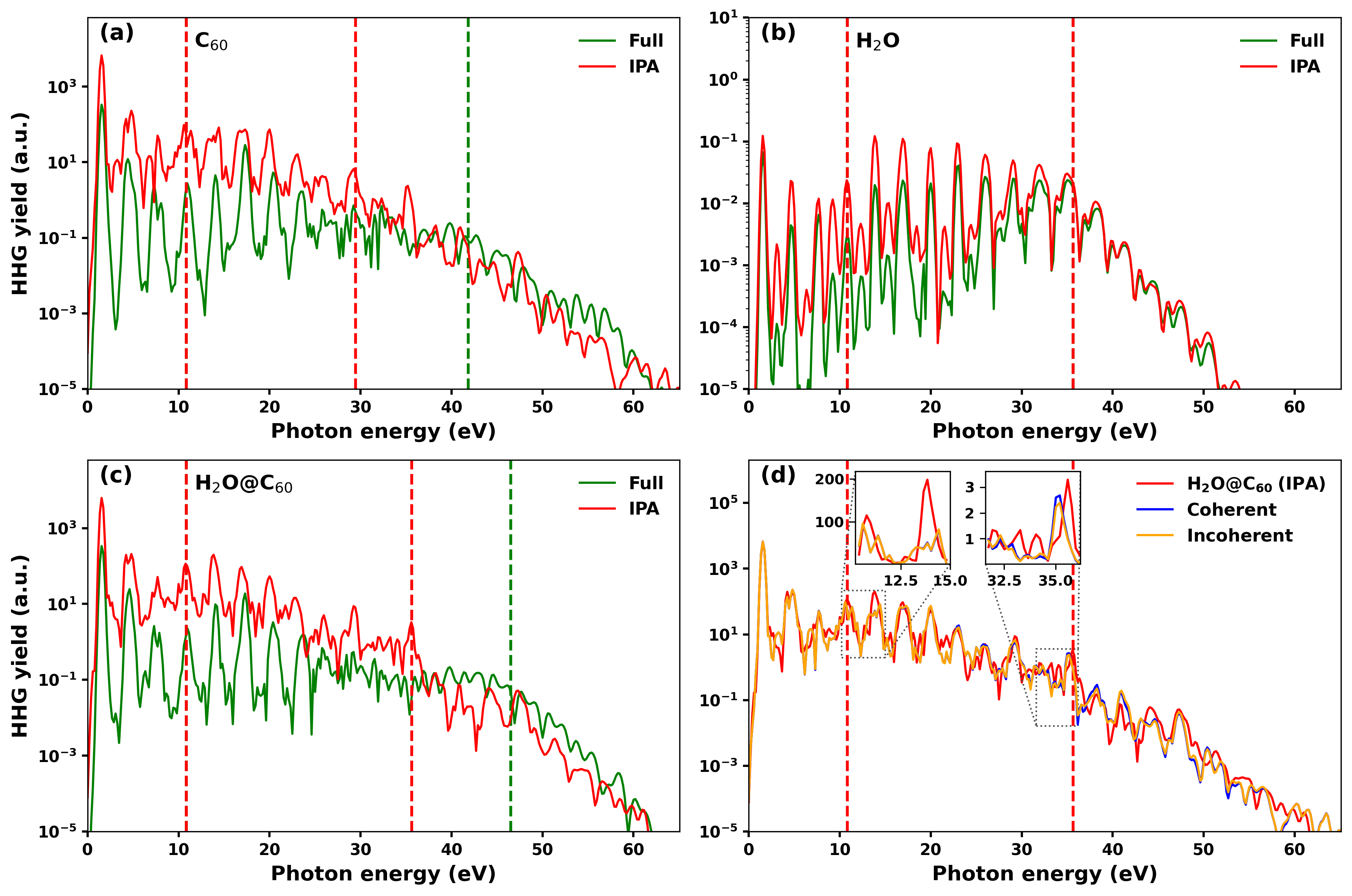}
\caption{Role of dynamical e-e interactions in HHG. (a-c) HHG spectra from C\textsubscript{60}, H\textsubscript{2}O, and H\textsubscript{2}O@C\textsubscript{60}, calculated with the full simulations (Full) and with the KS potential frozen to its ground-state form (IPA). The dashed lines mark the harmonic plateau in their respective cases. (d) HHG from H\textsubscript{2}O@C\textsubscript{60} within IPA, compared to the coherent and incoherent sums of the separate C\textsubscript{60} and H\textsubscript{2}O responses, also within IPA. Insets show enlarged views of the 7\textsuperscript{th}-10\textsuperscript{th} harmonics and of the upper plateau region.}  \label{fgr:fig.3}
\end{figure}

Next we explore the ultrafast electron dynamics in real-time using a Gabor analysis of the endohedral cage and the bare C\textsubscript{60} and water molecule. Fig.\ref{fgr:fig.2}(a) presents time-frequency analysis in the confined endofullerene. As expected, strong quantum interferences arise as fringe patterns above $\sim$H15, which mirror interferences observed directly in the HHG spectra in Fig.\ref{fgr:fig.1}(c). These structures clearly arise due to multi-orbital contributions that are expected due to the tightly spaced energy level structure of C\textsubscript{60}. Interestingly though, the interferences are slightly suppressed in the coherent/incoherent summation from the bare components (Figs.\ref{fgr:fig.2}(b) and (c)), especially around the minima around H20. This again supports the notion of orbital hybridization affecting this energy range in the encaged system, and the role of quantum coherence in such phenomena between the participating orbitals. Overall though, the temporal analysis uncovers that there are relatively weak alteration to femtosecond electron dynamics in the encaged system.   

%


\begin{figure}[H]
  \centering
  \includegraphics[width=1.0\linewidth]{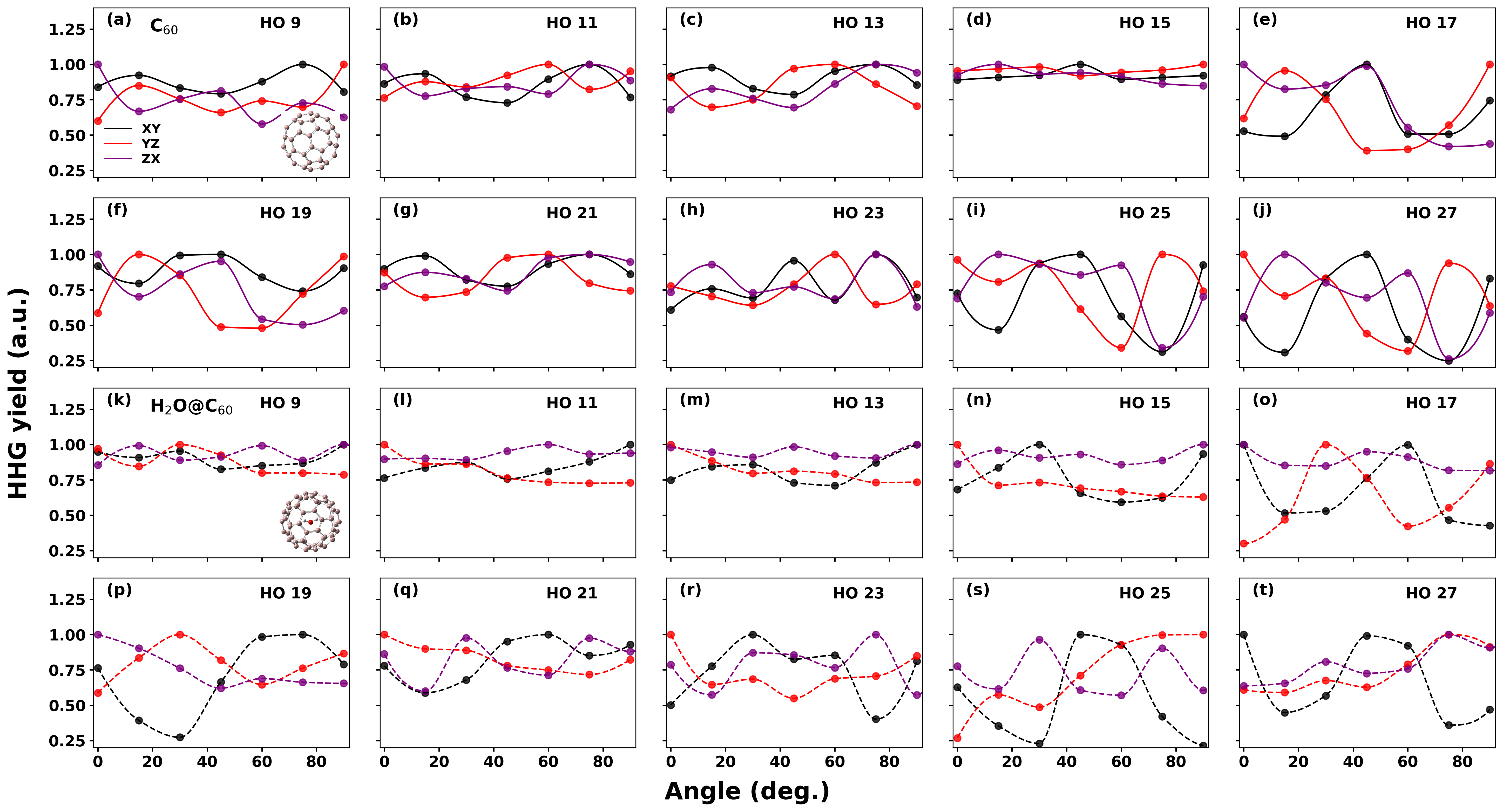}
  \caption{(a-j): Normalized yield of selected plateau harmonics of C\textsubscript{60} across a range of angular polarizations of the driving laser through three major planes. (k-t): The same color code as (a-j) with dashed lines for fullerene-encaged water. For a given harmonic, there are significant differences in yield at certain angles owing to presence of water inside C\textsubscript{60}.}
  \label{fgr:fig.4}
\end{figure}

We next explore the role of dynamical electron-electron (e-e) interactions in spectra, by comparing our full simulations to the independent particle approximation (IPA). In the IPA the KS potential is frozen to its GS form ($V_{KS}(t)=V_{KS}(t=0)$), while all orbitals still interact with the laser (Fig.~\ref{fgr:fig.3}. In free water, e-e interactions moderately reduce the harmonic yield, with the two levels of theory converging towards the cutoff. The HHG yield reduction is generically a result of renormalization of the Hartree interaction due to ionization, which more tightly binds electrons and therefore reduces HHG yields from ionized systems, as well as screening. Both effects are absent for non-interacting electrons. In C\textsubscript{60} and H\textsubscript{2}O@C\textsubscript{60} this effect is greatly enhanced, and HHG yields in the full simulation are reduced compared to IPA by one to two orders of magnitude. This suppression is present also in the linear response ($\sim$20-fold at the fundamental frequency), indicating its dynamical screening origins via the highly polarizable $\pi$-electron cloud of the cage. Notably, the 11\textsuperscript{th} harmonic ($\sim$17 eV) is suppressed much less than its neighbors. Since a collective response is absent in IPA by construction, this supports a plasmonic enhancement that competes with screening. Conversely, above $\sim$37 eV both levels of theory yield comparable emission, i.e. emission near the cutoff is much less sensitive to dynamical e-e interactions\cite{Dubey&Neufeld_arxiv1_2026}.

Importantly, the IPA also sheds light on the origin of the signatures of the encaged molecule. Figure~\ref{fgr:fig.3}(d) compares HHG from H\textsubscript{2}O@C\textsubscript{60} to the coherent and incoherent sums of its bare components, all calculated within IPA (analogously to Fig.~\ref{fgr:fig.1}(d)). Since dynamical e-e interactions are absent here, deviations from the sums reflect static changes to the electronic structure upon encapsulation, i.e. orbital hybridization. Clear deviations indeed persist, including the two-fold enhancement of the 9\textsuperscript{th} harmonic and the enhanced emission near the cutoff. Around 32.5 eV the sharp minimum is not reproduced, but the spectrum still differs substantially from both sums. This supports that hybridization contributes to the response in this region, while the minimum itself is shaped by dynamical interactions. In contrast, the enhancement of the 3\textsuperscript{rd} harmonic vanishes within IPA, and thus arises from the coupled dynamical response of the molecule and cage. The nano-cage therefore affects the light-matter interaction through both channels: modifying the electronic structure, and dynamically reshaping the field felt by the electrons. This implies that models employing a static cage potential can miss key aspects of the strong-field response of endohedral systems.

\begin{figure}[H]
  \centering
  \includegraphics[width=1.0\linewidth]{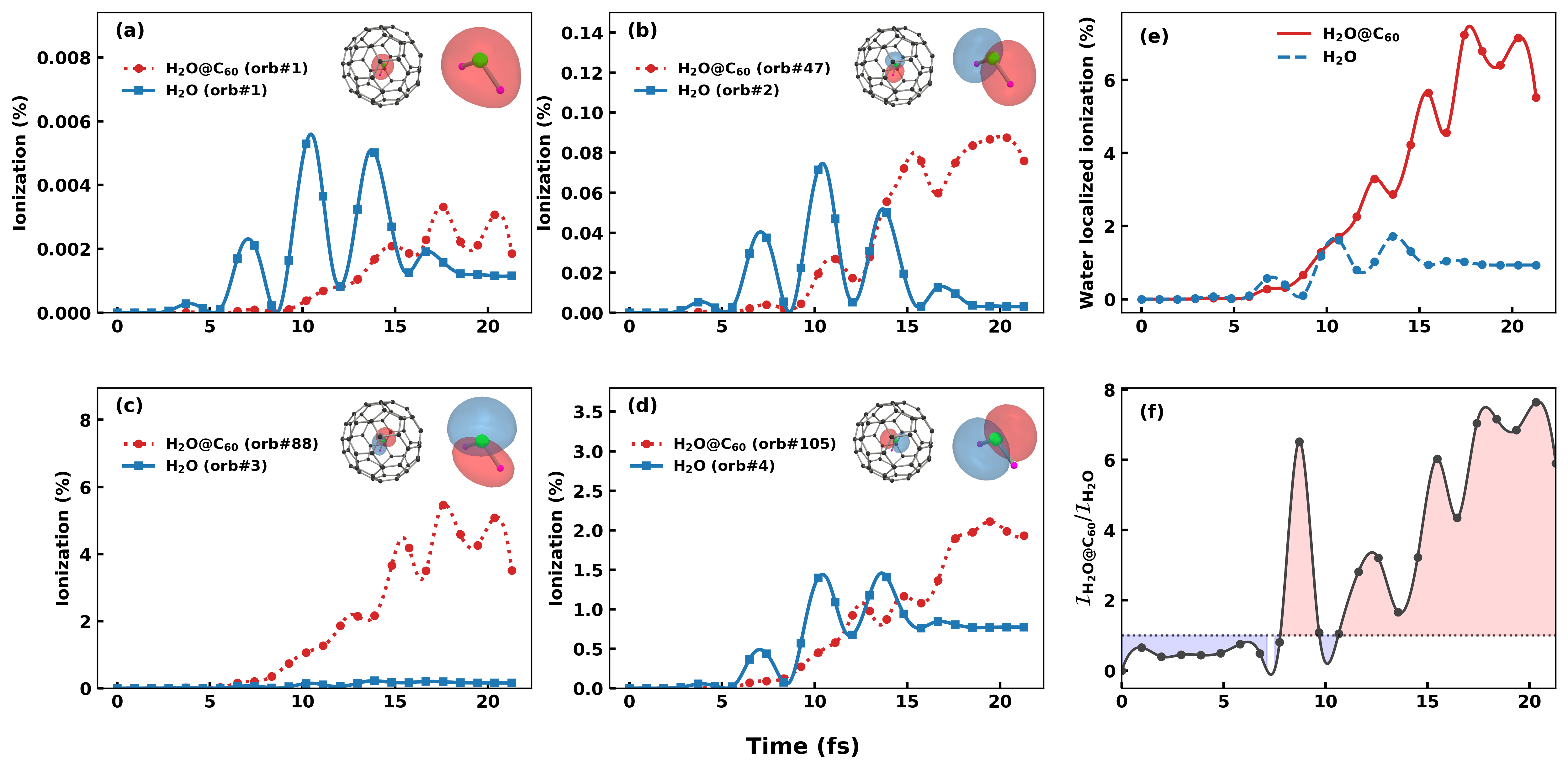}
  \caption{(a-d): Transient ionization from water-associated orbitals in fullerene-encaged water and occupied orbitals of free water. (e-f): Water localized ionization from all four water-associated orbitals in confined system and all occupied orbitals in free water (top), and their ratio.}
  \label{fgr:fig.5}
\end{figure}

We next explore other potential fingerprints of the enhanced light-matter coupling. In particular, we analyze the dependence of the harmonic emission on the laser polarization axis, which is sensitive to the symmetry and spatial structure of the contributing orbitals (Fig.~\ref{fgr:fig.4}). In bare C\textsubscript{60}, lower-order plateau harmonics are only weakly angle-dependent, reflecting the nearly spherical cage, whereas several harmonics from the 17\textsuperscript{th} onward are modulated by factors up to $\sim$4. This onset coincides with the cutoff expected for the HOMO ($\sim$26 eV), implying that the angular sensitivity arises from deeper-lying orbitals that start contributing to the emission at higher energies.

Remarkably, although water by itself emits much more weakly than C\textsubscript{60}, its encapsulation clearly reshapes this angular dependence. For several harmonics, the main effect in the XY plane is an angular shift of the emission pattern by $\sim$15$^\circ$, which is most pronounced for the 17\textsuperscript{th} harmonic, where the pattern is otherwise nearly unchanged. In other cases the angular contrast itself is modified, e.g. increasing from $\sim$1.3 to $\sim$3.7 for the 19\textsuperscript{th} harmonic. This indicates that the encaged molecule does not simply add its own emission to that of the cage, but lowers the symmetry of the combined quantum system and alters the response of C\textsubscript{60} as well. Since these signatures rely only on relative yields within a given harmonic, they do not require comparing absolute yields between different targets. We therefore expect that angle-resolved HHG from aligned endofullerenes could be developed into a spectroscopic probe of the encaged species, and potentially of the degree to which it is isolated or hybridized with its host cage. 


\subsection{Enhanced light-matter coupling}

Having established that encapsulation leaves fingerprints in HHG, we now directly address whether the light-matter coupling itself is enhanced. HHG is a coherent sum over all orbitals, such that the response of a single molecule is easily masked by that of the 240 valence electrons of the cage. We therefore separate the two subsystems by analyzing the orbital-resolved ionization. Inspecting the KS orbitals of H\textsubscript{2}O@C\textsubscript{60}, we identify four occupied orbitals that are strongly localized on the molecule and closely resemble those of free water (insets in Fig.~\ref{fgr:fig.5}(a-d)). Tracking their ionization and comparing it to that of free water isolates the effect of the cage on the molecule, while comparing the remaining orbitals to bare C\textsubscript{60} isolates the effect of the molecule on the cage.

\begin{figure}[H]
  \centering
  \includegraphics[width=0.9\linewidth]{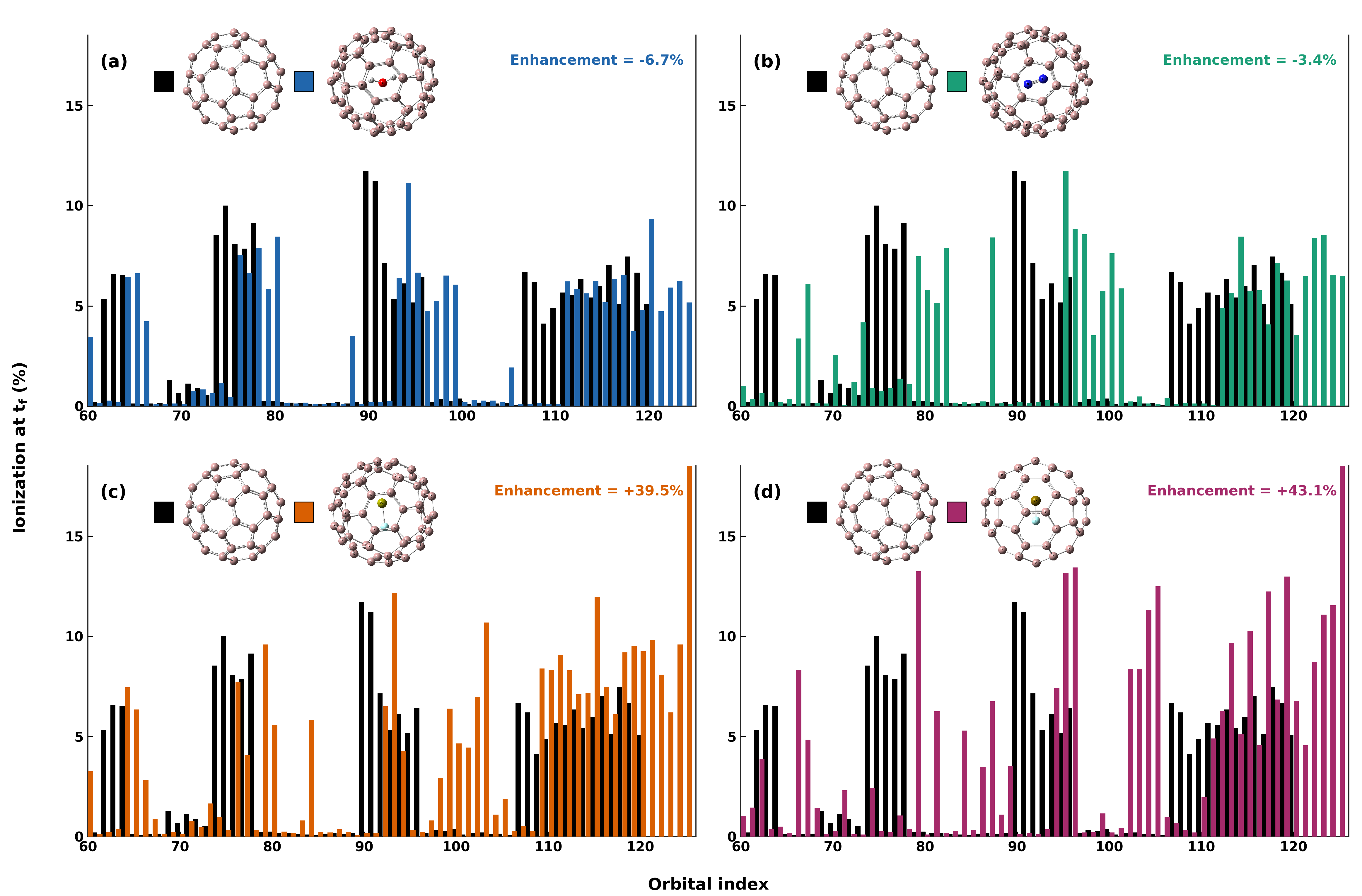}
  \caption{Effect of the encaged molecule on the laser-matter response of the cage. (a-d) Orbital-resolved ionization at the end of the laser pulse (t\textsubscript{f}) in H\textsubscript{2}O@C\textsubscript{60}, N\textsubscript{2}@C\textsubscript{60}, CaF@C\textsubscript{60}, and SrF@C\textsubscript{60}, respectively (colored bars), compared to bare C\textsubscript{60} (black bars). Orbitals below 60 are not shown (deeper bands that marginally contribute). The bar to the right of the dashed line in each panel denotes the change in total ionization per electron with respect to bare C\textsubscript{60}. Orbital indices of the C\textsubscript{60}-like states are shifted in the endohedral systems due to the additional molecular orbitals (see text).}
  \label{fgr:fig.6}
\end{figure}


We begin with the molecule. Figure~\ref{fgr:fig.5}(a-d) shows that, towards the end of the pulse, all four water-like orbitals are ionized more strongly inside the cage than in free water, directly indicating enhanced coupling to the laser. Strikingly, the enhancement is highly orbital-selective, ranging from factors of $\sim$2.5 for the lowest and highest water-like orbitals, up to $\sim$30 for the two intermediate ones. Notably, this impacts which orbital dominates the response: ionization of free water is dominated by its HOMO, but inside the cage it is dominated by the water-like orbital below it (HOMO-1, Fig.~\ref{fgr:fig.5}(c)). Such behavior cannot be explained by the cage merely rescaling the laser field, which would be expected to favor the weakly-bound HOMO. Rather, it suggests that the coupling is also reshaped by the interaction of individual orbitals with the electronic states of the cage.

Summing over all water-like orbitals (Fig.~\ref{fgr:fig.5}(e,f)), the total ionization of the encaged molecule is enhanced by a factor of $\sim$10. Notably, this enhancement builds up dynamically. In the rising edge of the pulse, ionization is initially suppressed compared to free water, consistent with the cage electrons screening the laser. Around the peak of the pulse the trend reverses, and ionization grows while that of free water saturates. The cage thus plays a dual role, initially shielding the molecule, and subsequently acting as a nano-cavity that enhances its interaction with the laser. This suggests that the coupling of a single molecule to intense light can be controlled by its nano-environment, without altering the laser itself. 
We next turn to the opposite side of the coupling, i.e. how the encaged molecule affects the response of the cage. Figure~\ref{fgr:fig.6} compares the orbital-resolved ionization at the end of the pulse in bare C\textsubscript{60} and in four endohedral systems (H\textsubscript{2}O, N\textsubscript{2}, CaF, and SrF $@C_{60}$). Note that the additional molecular orbitals in the endohedral systems shift the indices of the C\textsubscript{60}-like orbitals (e.g. by up to 4 in H\textsubscript{2}O@C\textsubscript{60}), such that part of the apparent differences in Fig.~\ref{fgr:fig.6} simply reflects this relabeling of levels. Nevertheless, an effect remains when comparing corresponding orbitals. In H\textsubscript{2}O@C\textsubscript{60} it is modest: the ionization of the main C\textsubscript{60}-like orbitals is reduced by $\sim$8\% overall, most clearly in the group around orbital indices 70-80 of C\textsubscript{60} (there by $\sim$17\%), while the orbitals closest to the HOMO are approximately unaffected.

In the other systems the effect varies. In N\textsubscript{2}@C\textsubscript{60}, individual C\textsubscript{60}-like orbitals are enhanced/suppressed by factor up to $\sim$2, though these changes largely cancel out in the total ionization yields. The effect is clearest in CaF@C\textsubscript{60} and SrF@C\textsubscript{60}, where the total ionization per electron increases by $\sim$40\% compared to bare C\textsubscript{60}. Importantly, this does not arise solely from the additional electrons of the molecule: the highest-lying C\textsubscript{60}-like bands are themselves ionized $\sim$1.4 times more strongly on average, even though their ionization energies hardly change upon encapsulation. This indicates that the molecule directly modifies the coupling of the cage electrons to the laser as well. The strength of this effect correlates with the electronic structure of the guest, being weak for the closed-shell H\textsubscript{2}O and N\textsubscript{2}, and strong for the open-shell CaF and SrF that host a loosely-bound unpaired electron. We note that an equivalent analysis of the encaged molecule (as in Fig.~\ref{fgr:fig.5}) is less well-defined for these systems, since their molecular orbitals hybridize more strongly with the cage and cannot be uniquely assigned. Still, the newly hybridized orbitals in all cases ionize more strongly compared to the bare molecules (not presented). 

Overall, these results establish that light-matter coupling in endohedral fullerenes is a two-way street: the cage enhances the interaction of the molecule with the laser, while the molecule can in turn reshape that of the cage. The choice of encaged species thus provides a chemical knob for tuning strong-field interactions at the nanoscale.

\section{Summary and Outlook}

To summarize, we explored with \textit{ab-initio} simulations how encapsulating a single molecule inside a fullerene alters its interaction with intense femtosecond lasers, and that of the cage itself. By isolating the molecule-like orbitals of H\textsubscript{2}O@C\textsubscript{60} and tracking their ionization, we showed that the coupling of the encaged molecule to the laser is strongly enhanced, potentially by more than an order of magnitude. This enhancement is orbital-selective and builds up dynamically during the pulse where screening competes with enhanced coupling. We further showed that this effect acts two-ways, also altering the response of the fullerene. This effect is modest for closed-shell molecules (e.g. H\textsubscript{2}O, N\textsubscript{2}), but substantial for open-shell ones (CaF, SrF), for which the total ionization per electron can increases by as much as $\sim$40\% compared to bare C\textsubscript{60}. We also identified fingerprints of the molecular encagement in HHG, including enhancement of select harmonics, spectral minima, and an extended cutoff, which arise also away from the plasmonic resonance of C\textsubscript{60}. The molecule additionally shifts and reshapes the angular dependence of HHG. By comparing to the independent particle approximation, we established that dynamical electron-electron interactions play a central role in strong-field responses of endofullerenes, suppressing HHG by up to two orders of magnitude, a mechanism that competes with plasmonic enhancements.

Looking forward, our results establish endohedral fullerenes as a platform for enhancing and controlling strong-field light-matter interactions at the single-molecule level, without requiring cavities or tuning the laser parameters. The choice of encaged molecule provides a chemical knob for this control, which could be further extended by varying the size, symmetry, and charge state of the cage. We expect our predictions to motivate experiments, especially since H\textsubscript{2}O@C\textsubscript{60} has already been synthesized \cite{synthesis_h2o-c60_science2011}, with orbital- or fragment-resolved photoionization and angle-resolved HHG. In the longer term, such measurements could be developed into ultrafast spectroscopies of confined molecules and host-guest interactions, while the enhanced coupling could be exploited for coherent control of single molecules with potential relevance to emerging quantum technologies.

\section*{Notes}

The authors declare no competing financial interest.

\section*{Data Availability Statement}

The data supporting the findings of this study are presented in the main text and Supporting Information. Additional data and codes can be obtained from the corresponding authors upon reasonable request.

\section*{Acknowledgements}

O.N. gratefully acknowledges the scientific support of Prof. Dr. Angel Rubio and the Young Faculty Award from the National Quantum Science and Technology program of Israel’s Council of Higher Education Planning and Budgeting Committee. O.N. and K.A.D. gratefully thank the Technion Helen Diller Quantum Center for financial support.

\section*{Supporting information}

The following files are available free of charge.
\begin{itemize}
  \item Filename-1: si.pdf
\end{itemize}




  
  

\bibliography{ref}
\clearpage


\section*{Supplementary material}

# 1 Convergence Tests

## 1.1 Time Step Convergence

It is clear from Fig.S1 that our simulations are well-converged against the selected time step of 0.2 a.u. We compared time steps 0.1 and 0.2 a.u. and found a strict convergence- both the harmonic profiles are coincident.

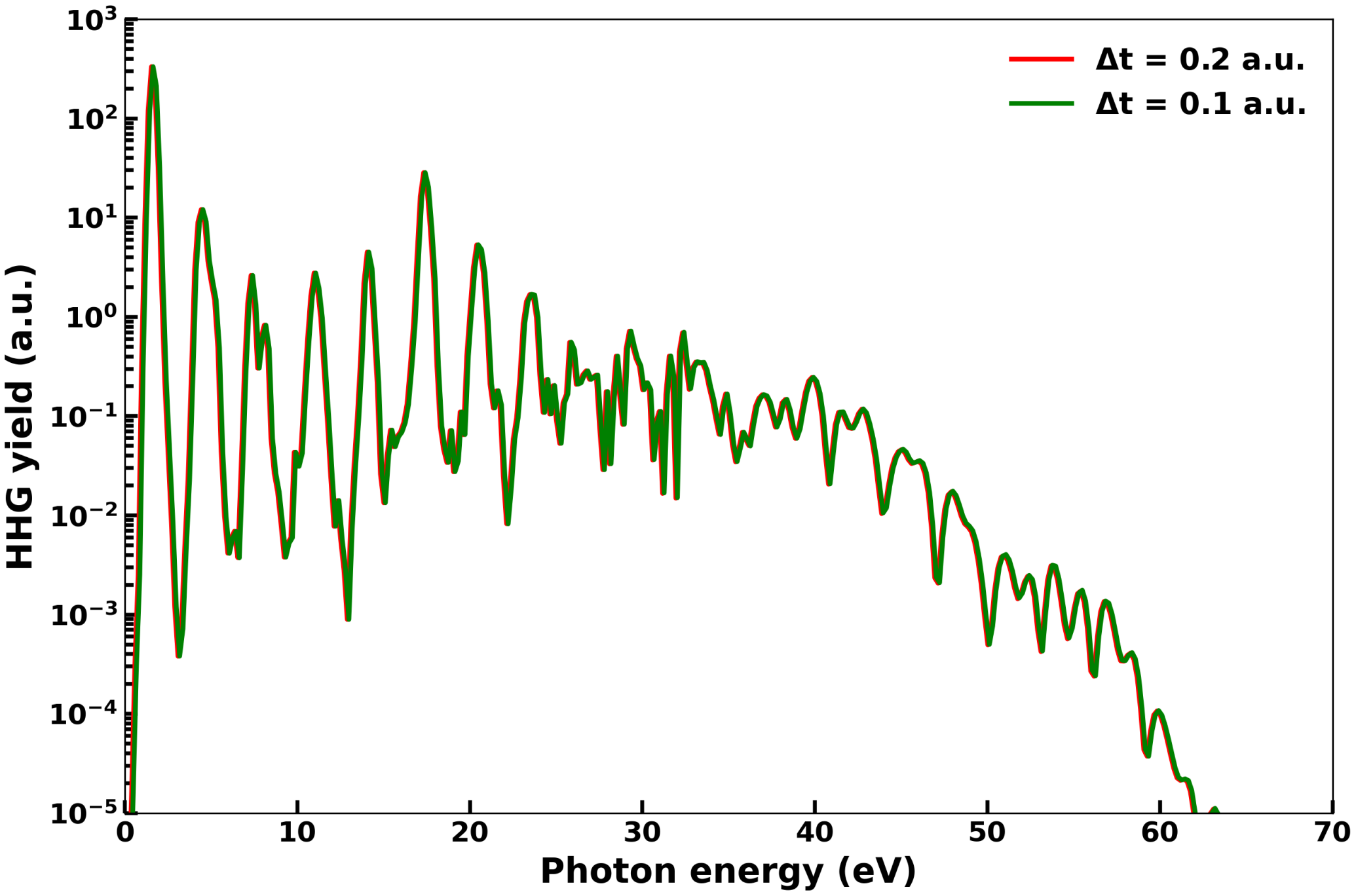


Figure S1: Harmonic emission of $C_{60}$ is simulated using two different time steps during time-propagation of the orbitals under the driving laser field.

## 1.2 Complex Absorbing Potential (CAP) Width Convergence

Fig.S2 presents a convergence test for CAP widths, where widths are varied from 20 a.u. upto 30 a.u. within a simulation box of radius 50 a.u. It is evident that our selected CAP width (20 a.u.) is strictly converged against the variation.

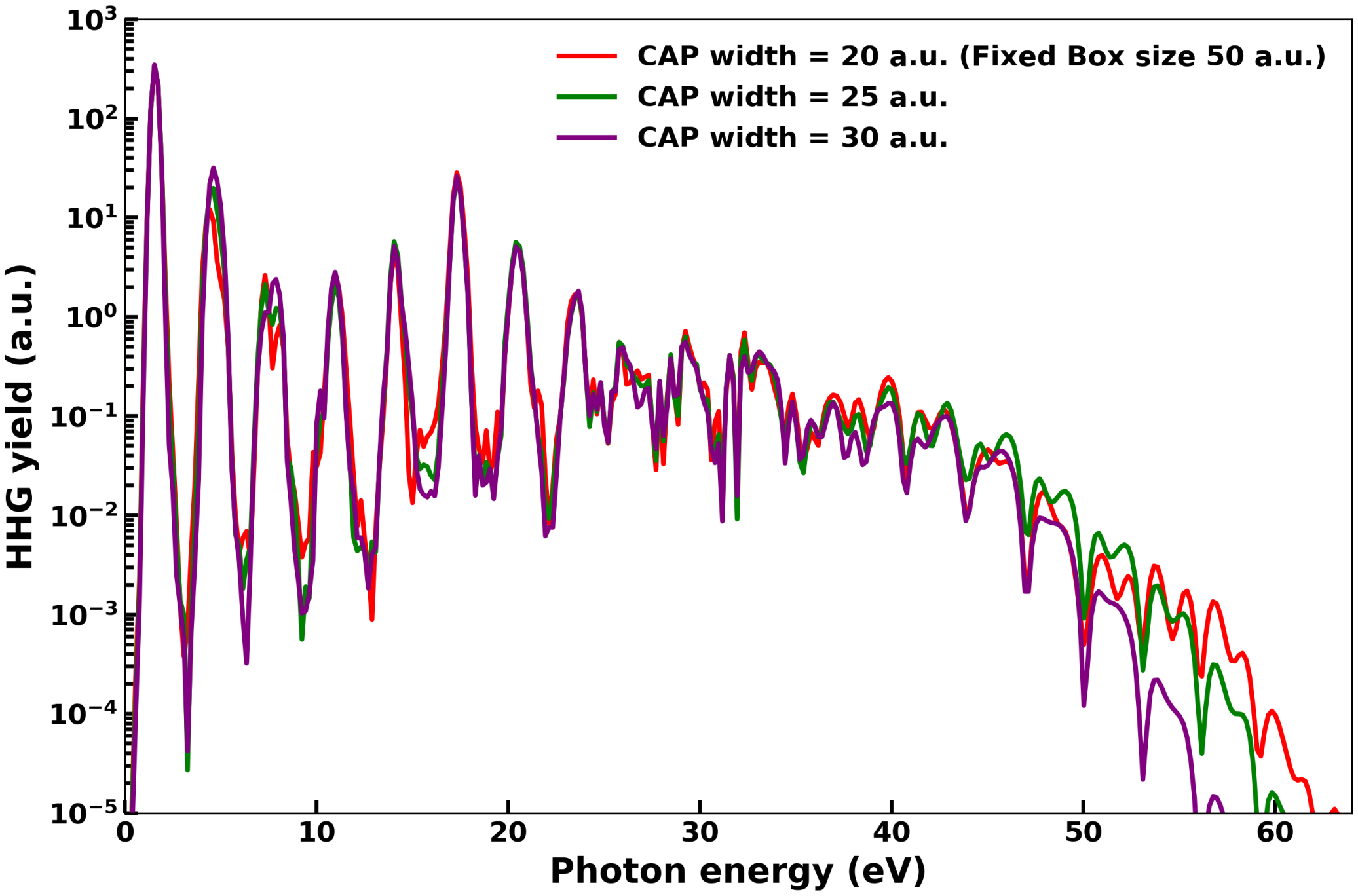


Figure S2: For a fixed simulation box size of 50 a.u. for $C_{60}$, CAP widths are varied and tested against convergence.

## 1.3 Simulation Box Size Convergence

We vary simulation box radius in a wide range keeping CAP width fixed at a converged value of 20 a.u. Fig.S3 illustrates that radii 35 and 40 a.u. are insufficient for accurate HHG simulation. It ensures that our selected box radius at 50 a.u. is well converged for simulations.

## 1.4 Combined Convergence of Simulation Box Size and CAP Width

Fig.S4 illustrates that our choice of a CAP width of 20 a.u. for a simulation box radius of 50 a.u. is a balance and well-converged choice. It is evidenced by the simultaneous equal increment in the box radius and CAP width- the curves remain almost coincided in the entire energy range except the far cut-off tail around the lowest yield.

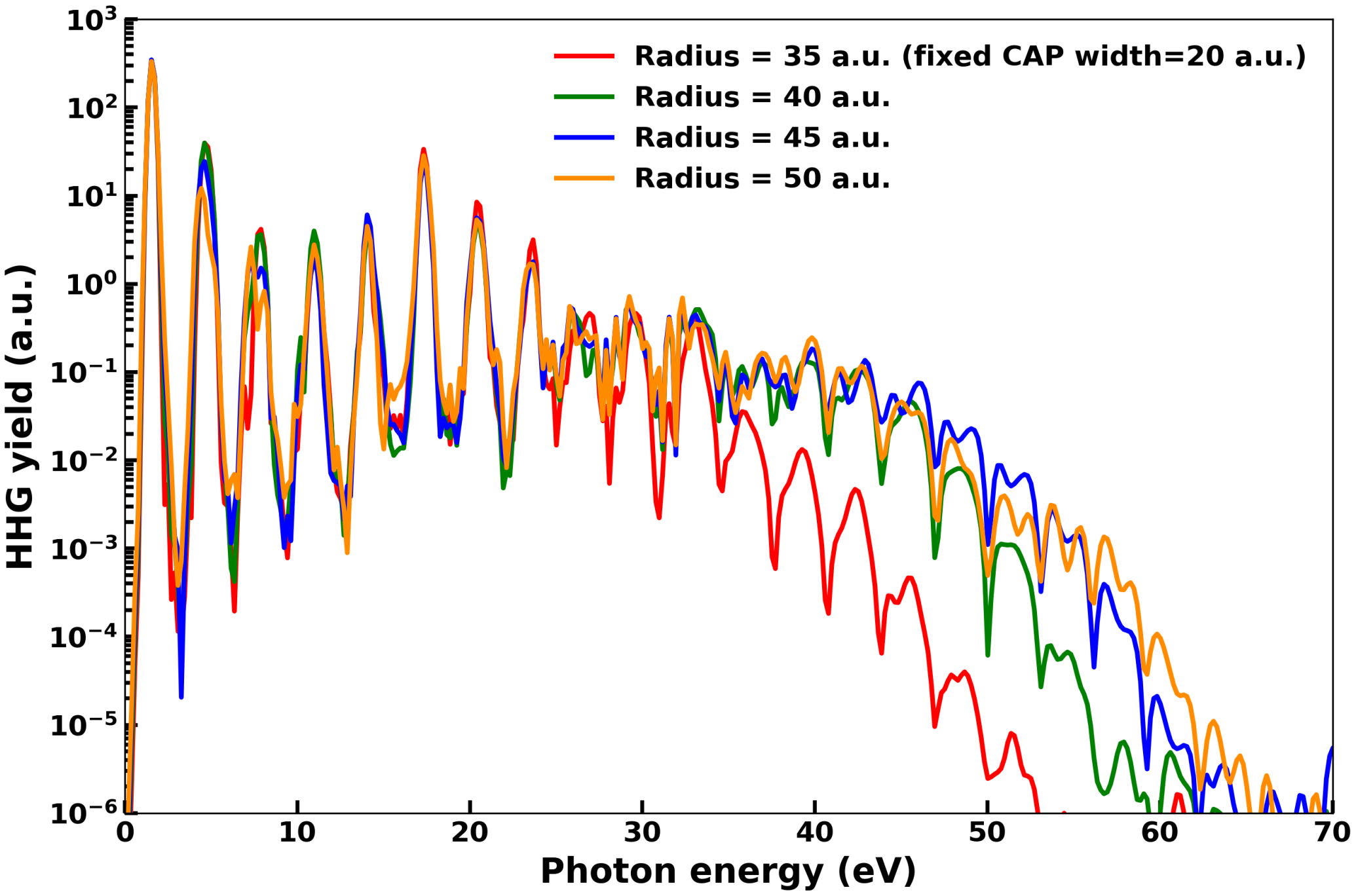


Figure S3: Keeping CAP width fixed at 20 a.u. for $C_{60}$, simulation box radius is varied in a range of 35-50 a.u.

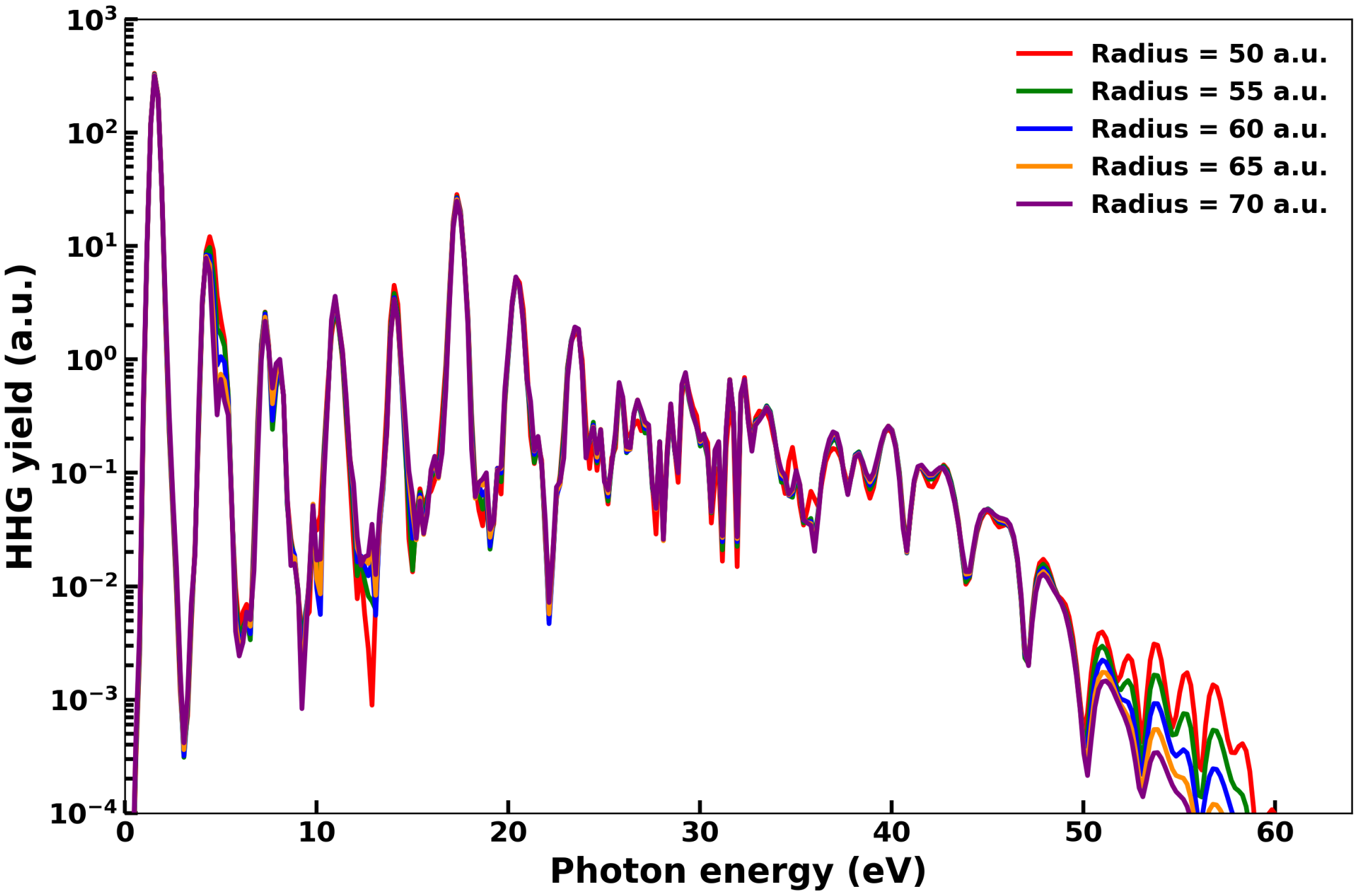


Figure S4: Keeping a CAP width of 20 a.u. at 50 a.u. radius, as we increase the radius successively, the corresponding CAP width is also increased by the same value.

# 2 Additional Results

## 2.1 Time-evolution of orbital-resolved ionizations in free molecules

Figs.S5 and S6 present orbital-resolved ionizations for the four selected molecules evolving with the driving laser field. The orbitals presented count from HOMO-3 to HOMO. We can notice that some orbitals have preferentially dominant ionizations compared to the other orbitals for a given molecule.

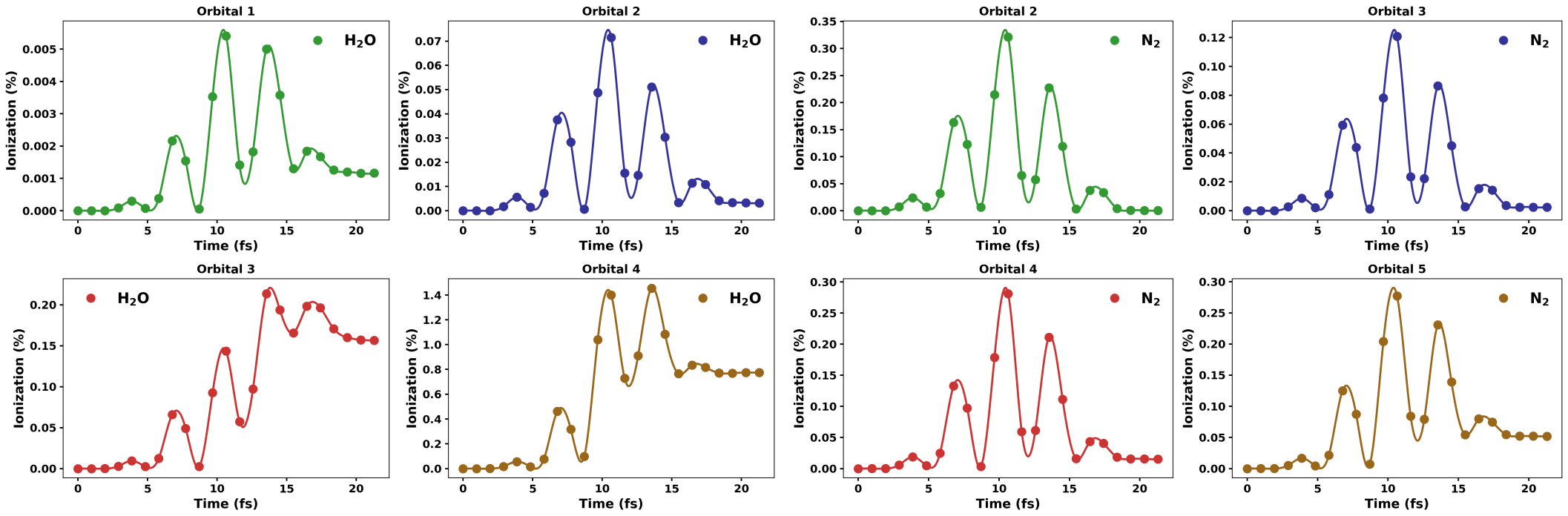


Figure S5: Time evolution of orbital-resolved ionization from HOMO-3 to HOMO in molecules $H_2O$ and $N_2$.

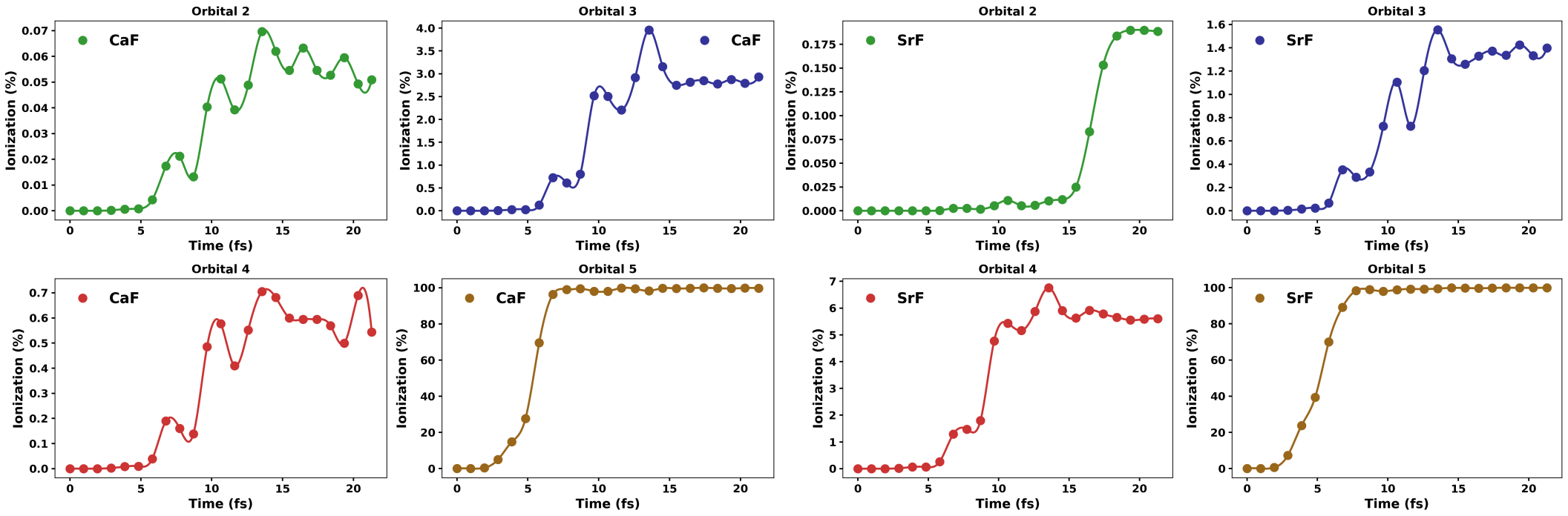


Figure S6: Orbital-resolved ionizations evolving with the driving laser field for HOMO-3 up to HOMO in molecules CaF and SrF.

## 2.2 Ionization energies of the selected endohedral systems, molecule- and $C_{60}$-only entities

Calculated ionization energies (in terms of the ground state KS eigenvalues) for HOMO and the innermost orbitals for the selected systems are provided in Table S1.

Table S1: Ionization energies for the HOMO and the innermost valence orbitals (in a.u.) of the selected molecule-encaged endohedral systems, their free molecular counterparts, and fullerene $C_{60}$.

| System | HOMO | Innermost |
| --- | --- | --- |
| $C_{60}$ | 0.273401 | 0.951162 |
| $H_2O@C_{60}$ | 0.276316 | 1.006469 |
| $N_2@C_{60}$ | 0.277344 | 1.114610 |
| $CaF@C_{60}$ | 0.225585 | 1.419516 |
| $SrF@C_{60}$ | 0.224145 | 1.468835 |
| $H_2O$ | 0.508049 | 1.151973 |
| $N_2$ | 0.572081 | 1.261379 |
| CaF | 0.232736 | 1.466308 |
| SrF | 0.221823 | 1.494026 |


\end{document}